\documentclass{egpubl}
\usepackage{eurovis2026}

\EuroVisShort  

\usepackage[T1]{fontenc}
\usepackage{dfadobe}

\usepackage{cite}  
\BibtexOrBiblatex
\electronicVersion
\PrintedOrElectronic
\ifpdf \usepackage[pdftex]{graphicx} \pdfcompresslevel=9
\else \usepackage[dvips]{graphicx} \fi

\usepackage{egweblnk}

\usepackage{graphicx}
\usepackage{subcaption}

\title[Why LLM-Based VIS Needs Data Management]%
      {Garbage In, Generated Insight Out?\\
       Why LLM-Based Visualization Needs Data Management}

\author[C. Faßbender \& B. Greiner]
 {\parbox{\textwidth}{\centering Christina Faßbender$^{1}$
         and Benjamin Greiner$^{1}$} \\
 {\parbox{\textwidth}{\centering
         $^1$Fraunhofer Institute for Applied Information Technology FIT,
         Sankt Augustin, Germany
       }
 }
}

\begin{document}

\maketitle

\begin{abstract}

Large language models (LLMs) and AI-assisted software development challenge a
long-standing assumption in visualization research: that transferring a
visualization technique into practice requires researchers to build and maintain
complete visualization applications. Modern coding agents can increasingly
generate interfaces, connect software libraries, transform data, and compose
use-case-specific visualization workflows on demand. This raises the provocative
possibility that generic visualization applications may become less important
research artifacts.

We argue that this development does not eliminate the gap between visualization
research and practical application, but shifts its bottleneck. Generated
visualization systems still depend on data whose quality, structure, semantics,
transformations, provenance, and usage constraints must be represented and
managed correctly. While graphical interfaces may increasingly become generated
and disposable, the underlying data infrastructure cannot.

Building on established data management principles and examples from the VIS
literature, we identify the data management requirements of AI-assisted
visualization and derive guidelines for designing visualization components that
are reusable by both humans and AI systems. We propose a shift from sustainable
visualization applications toward sustainable data and visualization
infrastructure: persistent data, semantics, provenance, governance, and reusable
visualization building blocks combined with dynamically generated,
use-case-specific application layers.

\ccsdesc[500]{Human-centered computing~Visualization}
\ccsdesc[500]{Information systems~Data management systems}

\printccsdesc
\end{abstract}

\section{Introduction}

Recent advances in large language models (LLMs) and AI-assisted software
development challenge a long-standing assumption in visualization research:
that transferring a visualization technique into practice requires researchers
to develop, package, and maintain a complete visualization application.
Modern coding agents can increasingly generate user interfaces, connect
software libraries, transform data, and compose application-specific workflows
from natural-language instructions.

This development raises a provocative possibility for visualization research:
perhaps researchers no longer need to invest substantial effort in developing
generic graphical user interfaces and integrated visualization systems.
Instead, visualization techniques could be published as reusable libraries,
APIs, and software components, while AI-assisted development environments
assemble these building blocks into applications tailored to individual
datasets, users, and use cases.

Such a development could address an important part of the long-standing gap
between visualization research and visualization software. Building generic
visualization applications is expensive. They must support heterogeneous data,
different analytical workflows, diverse users, and changing requirements.
Research prototypes, in contrast, are typically developed for a particular
research question and rarely provide the robustness, documentation,
maintainability, and usability expected from production software.

LLMs potentially change this trade-off. If application-specific interfaces can
be generated cheaply and repeatedly, the graphical application itself may no
longer need to be the persistent artifact of visualization research.

However, we argue that this does not eliminate the VisGap. Rather, it shifts
its bottleneck.

Regardless of whether a visualization interface is written manually or
generated by an LLM, it ultimately operates on data. These data have structure,
semantics, quality constraints, transformation histories, provenance, and usage
conditions. An LLM may generate code that loads a dataset and creates a
visually plausible representation, but it cannot compensate for missing
semantics, undocumented transformations, inconsistent units, unknown data
quality, or inaccessible provenance.

This problem is particularly important because generated applications can make
it easier to turn questionable data and implicit assumptions into convincing
visual outputs. The traditional principle of ``garbage in, garbage out'' thus
takes on a new dimension in AI-assisted visualization: \emph{garbage in may
produce convincing generated insight out}.

Work on dataspace-enabled analytics further illustrates how heterogeneous data sources, semantic interoperability, and governance constrain the analytical workflows that can be built on top of them \cite{Fassbender2024Dataspace}.

Several studies already demonstrate that inadequate data preparation can result
in misleading visual interpretations even when established visualization
techniques are used correctly \cite{Juergens2020TrustworthyCM}. Such problems do
not disappear when the visualization itself is generated automatically.
Instead, faster generation of visual interfaces and analyses may increase the
importance of explicitly representing the assumptions and quality of the
underlying data.

Data management provides established concepts for addressing precisely these
problems. It encompasses the systematic collection, storage, transformation,
documentation, governance, and preservation of data. Data lifecycle models,
FAIR principles, provenance and lineage frameworks, explicit schemas and
metadata, and reproducible data pipelines provide mechanisms for making data
interpretable, trustworthy, and reusable.

We therefore propose a shift in how visualization research thinks about
sustainable software. Rather than requiring every visualization contribution
to result in a persistent and generic application, we distinguish between two
conceptual layers:

\begin{itemize}
    \item a \textbf{persistent infrastructure layer}, containing data,
    semantics, provenance, transformations, governance information, and
    reusable visualization components; and
    \item a \textbf{generated application layer}, containing
    use-case-specific workflows, visualization compositions, interactions,
    and graphical interfaces.
\end{itemize}

The latter may increasingly be generated, adapted, and eventually discarded.
The former must remain interpretable, reliable, reusable, and sustainable.

Based on this distinction, this position paper asks:

\begin{quote}
\emph{If LLMs can increasingly generate visualization applications on demand,
which parts of a visualization system still need to be explicitly designed,
managed, and sustained?}
\end{quote}

We argue that data management provides an important part of the answer.
Building on established data management principles and examples from the VIS
literature, we derive practical guidelines for visualization research in which
software components are increasingly consumed not only by human developers,
but also by AI-assisted development environments.

\section{Important Principles of Data Management}

Visualization systems operate within broader data ecosystems that determine
how data are created, structured, transformed, shared, and preserved. Data
management provides a set of well-established frameworks that formalize these
processes and define the conditions under which data remain interpretable,
trustworthy, and reusable.

In AI-assisted visualization, these frameworks become even more relevant
because information about data must increasingly be interpretable not only by
human developers but also by machines that generate or compose analytical
workflows.

\textbf{The Data Lifecycle Model
\cite{Kandel2012Enterprise}}

The data lifecycle model describes data as evolving entities that pass through
multiple stages, typically including collection, preprocessing, transformation,
analysis, preservation, and reuse. These stages are iterative rather than
linear, and each stage introduces assumptions, decisions, and potential sources
of error.

For AI-assisted visualization, explicit lifecycle information provides context
that cannot safely be inferred from the final dataset alone. Generated
applications should therefore operate on data together with information about
how those data were produced and transformed.

\textbf{FAIR Data Principles \cite{Borgman2015BigData}}

The FAIR principles define requirements for data stewardship that ensure data
are Findable, Accessible, Interoperable, and Reusable by both humans and
machines. FAIR emphasizes rich metadata, persistent identifiers, standardized
formats, and explicit usage conditions, without mandating open access.

The explicit inclusion of machines in the FAIR principles becomes particularly
relevant in the context of AI-assisted visualization. Machine-actionable
metadata and standardized interfaces provide information that AI agents can use
to discover, interpret, and combine data and software components.

\textbf{Provenance and Lineage Frameworks
\cite{Callahan2006VisTrails}}

Provenance and lineage frameworks capture the origin of data and the sequence
of transformations applied to it over time. Formal models, such as W3C PROV,
represent relationships between data entities, processing activities, and
responsible agents to ensure transparency and accountability.

In AI-assisted visualization, provenance must additionally account for
automatically generated transformations and analysis steps. Generated code
should not turn data processing into an opaque operation whose relationship to
the original data can no longer be reconstructed.

\textbf{Schema and Metadata Models
\cite{Abiteboul1995Foundations}}

Schemas and metadata formally describe the structure, semantics, and
constraints of data. They define data types, units, relationships, valid
values, and contextual meaning, serving as a shared contract between data
producers and consumers.

Such descriptions become particularly important when visualization code is
generated automatically. Without explicit semantics, an LLM must infer meaning
from column names, values, documentation, or contextual information,
introducing additional opportunities for incorrect assumptions.

\textbf{Separation of Concerns and Layered Architectures
\cite{Stonebraker2005Readings}}

Separation of concerns advocates structuring systems into distinct layers with
clearly defined responsibilities, such as data storage, data processing, and
presentation. Layered architectures improve modularity, scalability, and
maintainability.

This principle becomes particularly useful if application layers can be
generated dynamically. Stable interfaces between data management,
visualization functionality, and presentation allow application-specific
software to change without compromising the persistent data infrastructure.

\textbf{Reproducible and Open Science Frameworks
\cite{Munzner2009Nested}}

Reproducible science frameworks define reproducibility as the ability to
regenerate results using the same data, transformations, and analysis
conditions. From a data management perspective, reproducibility requires
versioned datasets, preserved metadata, and documented processing pipelines.

AI-generated code does not reduce this requirement. Dynamically generated
transformations and workflows introduce additional artifacts whose role in the
analysis must remain traceable.

\textbf{Data Governance and Responsibility Models
\cite{Wilkinson2016FAIR}}

Data governance frameworks establish rules and mechanisms for data access,
usage, accountability, privacy protection, and legal compliance. They define
who may use data, under what conditions, and for which purposes.

Automatically generated applications remain subject to the same privacy,
access, consent, and usage constraints as manually developed systems.
Technical ability to generate code that accesses or combines data does not
imply permission to do so.

\section{Why LLM-Based VIS Needs Data Management}

Visualization research and practice are fundamentally constrained and enabled
by the quality, structure, semantics, and governance of the underlying data.
AI-assisted software development may change how quickly visualization
applications can be created, but it does not remove these dependencies.

\textbf{Generated Visualization Quality Is Still Bounded by Data Quality.}

Visualization quality is inherently limited by the quality of the underlying
data. Poorly curated data, such as data with missing values, inconsistent
semantics, or undocumented transformations, cannot be corrected by visual
encodings alone. LLMs can make the creation of visualizations faster, but they
cannot make poor data correct.

Uncertainty can arise at multiple stages of a visual analytics process, from input data to transformations and interpretation. A taxonomy of uncertainty events \cite{Gillmann2023UncertaintyEvents} makes these failure points explicit; generated workflows should preserve rather than silently discard this information.

Indeed, AI-assisted visualization may amplify this problem by reducing the
effort required to produce polished and convincing visual representations.
Visually plausible generated results may obscure underlying flaws and foster
false confidence in an analysis.

\textit{Implication}: Data validation, quality information, cleaning, and
semantic consistency must be part of the persistent infrastructure available
to both developers and AI agents.

\textbf{Generated Visualization Pipelines Are Still Data Pipelines.}

Most visualization systems implement complex data pipelines involving
ingestion, transformation, aggregation, filtering, and enrichment. An LLM may
generate code for these operations within seconds, but they nevertheless remain
data transformations with assumptions and consequences.

When generated transformations remain embedded in transient application code,
their provenance and assumptions may disappear together with the application.

\textit{Implication}: Data transformations should be represented explicitly
and independently of generated interfaces whenever possible. Explicit schemas,
versioning, and provenance tracking increase the transparency, auditability,
and maintainability of generated visualization pipelines.

\textbf{Generated Interfaces Do Not Guarantee Reproducibility.}

The ability to regenerate an interface is not equivalent to the ability to
reproduce an analysis. Reproducibility depends not only on code and interaction
design but critically on the availability, documentation, and stability of
data and transformations.

Datasets may be shared without sufficient metadata, preprocessing steps may be
poorly documented, and automatically generated systems may introduce
additional transformations that are not represented in the final publication
or interface.

\textit{Implication}: Reproducibility should increasingly focus on persistent
data and workflow artifacts rather than preservation of the graphical
interface alone. Metadata standards, persistent identifiers, transformation
histories, and FAIR data principles remain fundamental.

\textbf{LLMs Need Data Semantics, Not Just Data Values.}

Visualization research often implicitly assumes that data semantics are known,
stable, and shared among all stakeholders. In reality, data semantics are
frequently ambiguous, domain-specific, or evolving over time. Column names,
units, and values alone rarely convey sufficient meaning.

Domain-specific applications illustrate why this matters: visualizing multimodal deep-learning results for lesion prediction requires interpretation of heterogeneous medical information, not merely matching fields to visual encodings \cite{Gillmann2021Multimodal}.

An LLM may infer semantics from available context, but such inference can be
incorrect. A generated visualization may therefore be syntactically valid and
visually plausible while representing the data incorrectly.

\textit{Implication}: Explicit schemas, semantic annotations, data
dictionaries, and ontology alignments become machine-readable contracts between
data infrastructure, visualization components, and AI agents.

\textbf{Scalability and Performance Remain Data Management Problems.}

As datasets increase in size, complexity, and heterogeneity, query performance,
indexing strategies, data partitioning, and storage organization directly
affect the responsiveness and usability of visualization systems. Generating
application code more efficiently does not eliminate these infrastructural
constraints.

AI-generated applications may even encourage rapid prototyping on small
datasets without considering whether the resulting pipeline scales to realistic
data volumes.

\textit{Implication}: AI-assisted visualization should leverage established
data management infrastructure rather than repeatedly generating ad hoc
solutions for storage, querying, indexing, and transformation.

\textbf{Generated Applications Do Not Eliminate Governance.}

Visualization increasingly supports high-stakes decision-making and operates on
data subject to privacy, consent, licensing, and access restrictions. LLMs make
it easier to combine data sources and rapidly create new analytical workflows,
but technical accessibility does not imply legal or ethical permission.

Data usage constraints and consent conditions may remain invisible at the
visualization layer unless they are explicitly represented.

\textit{Implication}: Governance information should become a machine-readable
part of the infrastructure from which applications are generated. AI-assisted
visualization must respect access control, privacy, consent, licensing, and
responsible-use requirements.

\textbf{VIS Researchers Should Not Repeatedly Reinvent Data Management
Solutions.}

Visualization systems frequently implement data cleaning, integration, schema
handling, provenance tracking, and related functionality independently.
Generative AI could exacerbate this tendency by making it easy to generate yet
another application-specific implementation.

At the same time, AI-assisted software development creates an opportunity to
reuse mature data management functionality more systematically if the relevant
components and interfaces are sufficiently well documented.

\textit{Implication}: Stronger integration of established data management
infrastructure allows both human developers and AI agents to build on existing
knowledge rather than repeatedly re-solving well-understood problems.

\textbf{Disposable GUIs Require Sustainable Infrastructure.}

In applied settings, visualization systems often fail not because of inadequate
visual design but because of unstable data sources, undocumented
transformations, changing schemas, and high maintenance costs.

If graphical interfaces become easier to generate and adapt, maintaining a
single generic GUI may become less important in some application contexts.
However, this shifts rather than removes sustainability requirements.

\textit{Implication}: Long-term investment should focus on stable data
interfaces, semantics, provenance, transformations, governance, and reusable
visualization components that allow application layers to evolve independently.

\section{Recommendations for Data-Managed AI-Assisted Visualization}

Based on these observations, we reformulate established data management
principles as guidelines for visualization research in an environment where
software is increasingly generated or assembled by AI systems. The guidelines
focus on those artifacts that must remain reliable and reusable even if
application-specific interfaces become increasingly dynamic.

\textbf{Guideline 1: Treat Data as a First-Class, Machine-Accessible Design
Artifact}

Visualization research should treat data not merely as input but as a primary
design artifact whose structure, quality, semantics, and constraints are
explicitly considered throughout the visualization process. In AI-assisted
visualization, this information should additionally be accessible to machines.

\textit{Example.}
Isenberg et al. \cite{Isenberg2017Vispubdata} present vispubdata.org, a curated
and openly available dataset of IEEE VIS publications that includes cleaned
metadata, standardized fields, and documented data collection procedures. The
work explicitly foregrounds data curation as a prerequisite to visualization
and meta-analysis, rather than as an incidental preprocessing step.

\textit{Take-away.}
Treating data as a first-class artifact enables visualization research that is
systematic, reusable, and reflective of underlying assumptions. Explicitly
curated datasets additionally provide more reliable foundations for
AI-assisted generation of downstream analytical workflows.

\textbf{Guideline 2: Make Data Structure and Semantics Explicit}

Visualization systems should rely on explicit schemas, metadata, and semantic
descriptions rather than informal or inferred interpretations of data
attributes. This requirement becomes particularly important when AI systems
select or configure visualization components.

\textit{Example.}
Deng et al. \cite{Deng2020VisImages} introduce VisImages, a large-scale,
expert-annotated visualization dataset with a carefully defined taxonomy,
explicit attribute semantics, and structured metadata. The dataset is designed
to support downstream analysis and machine learning tasks, requiring precise
and shared interpretations of visual and data attributes.

\begin{figure*}[t]
    \centering
    \begin{subfigure}[t]{0.4\textwidth}
        \centering
        \includegraphics[width=\textwidth]{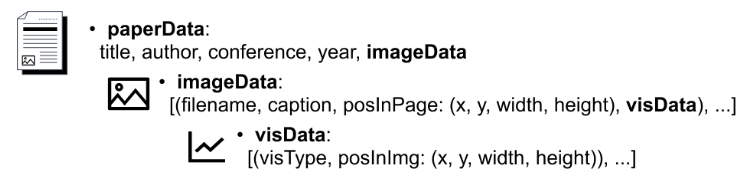}
        \caption{}
        \label{fig:sub:a}
    \end{subfigure}
    \hfill
    \begin{subfigure}[t]{0.25\textwidth}
        \centering
        \includegraphics[width=\textwidth]{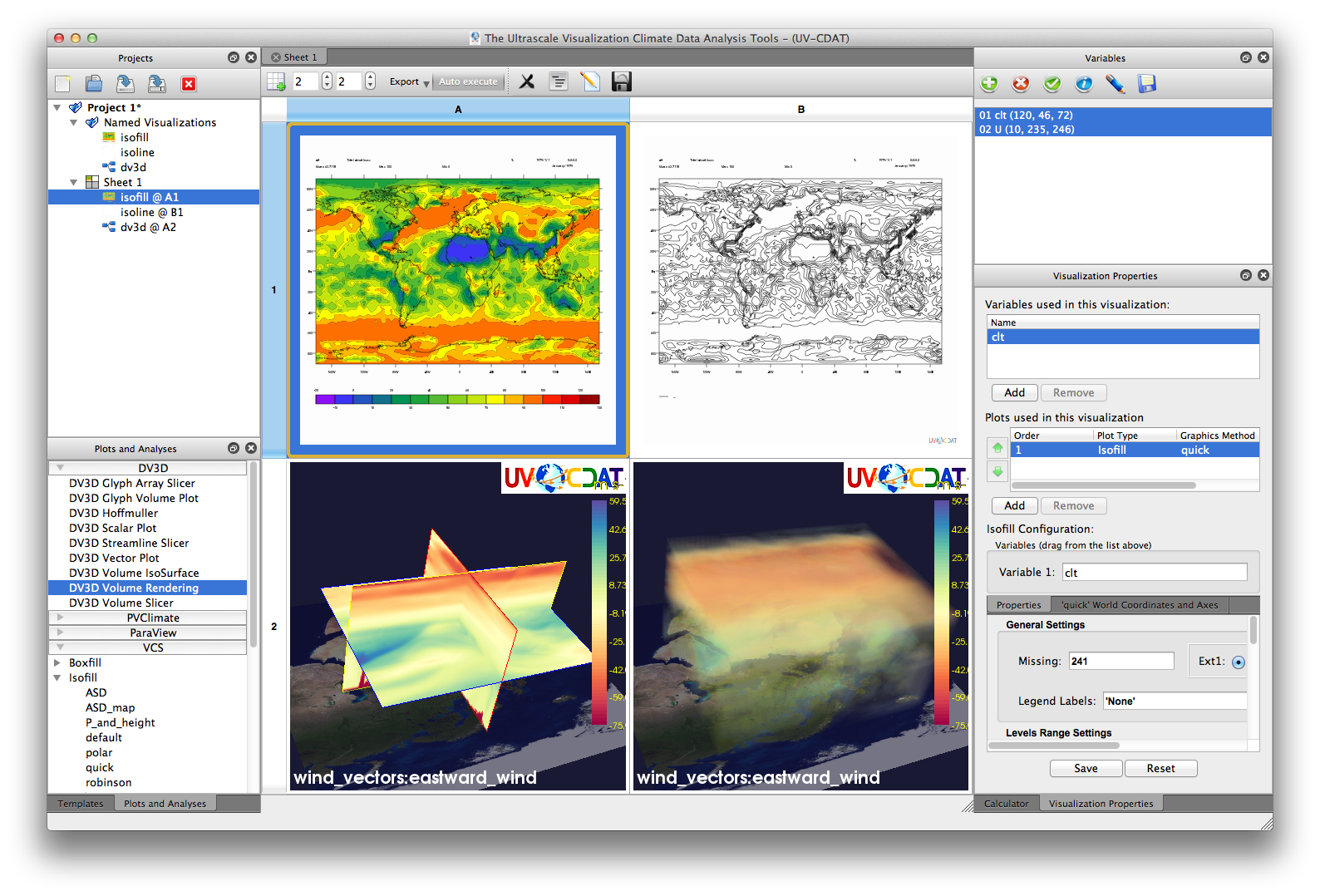}
        \caption{}
        \label{fig:sub:b}
    \end{subfigure}
    \hfill
    \begin{subfigure}[t]{0.32\textwidth}
        \centering
        \includegraphics[width=\textwidth]{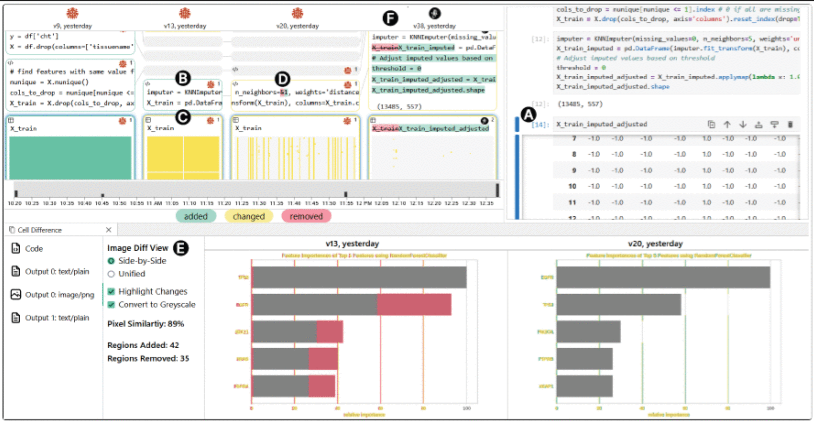}
        \caption{}
        \label{fig:sub:c}
    \end{subfigure}

    \caption{Examples of visualization contributions that successfully
    incorporate data management principles. (a) VisImages provides structured
    metadata and explicit semantics for visualization data. (b) VisTrails
    introduces a provenance-aware workflow model in which data transformations
    are captured explicitly. (c) Loops connects code, data, tables, and visual
    outputs through provenance information.}
    \label{fig:three-subfigures}
\end{figure*}

\textit{Take-away.}
By formalizing data structure and semantics, this work illustrates how explicit
data descriptions reduce ambiguity and enable reuse across tasks. Such
descriptions can additionally provide machine-readable context for selecting,
configuring, and composing visualization techniques.

\textbf{Guideline 3: Capture and Preserve Generated Data Transformations}

All data transformations performed in support of visualization should be
recorded as explicit, inspectable, and reproducible artifacts, regardless of
whether they were implemented manually or generated by an AI system.

\textit{Example.}
The VisTrails \cite{Callahan2006VisTrails} system introduces a
provenance-aware workflow model in which all data transformations are
explicitly captured, versioned, and reproducible. Although not limited to
visualization, VisTrails has been widely adopted and cited within the VIS
community as a model for managing transformation pipelines in visual
analytics.

\textit{Take-away.}
VisTrails demonstrates that visualization results are inseparable from the
transformations that produced them. The increasing use of generated code
strengthens rather than weakens the need for explicit workflow and
transformation representations.

\textbf{Guideline 4: Integrate Provenance into AI-Assisted Visual Analysis}

Visualization systems should capture and expose data provenance, including
transformation history and interaction-driven analysis steps. In AI-assisted
systems, this should also include automatically generated processing steps.

\textit{Example.}
Eckelt et al. \cite{Eckelt2025Loops} present Loops, a system that visualizes
provenance in computational notebooks by tracking relationships between code,
data, tables, and visual outputs. The system allows analysts to inspect and
compare different analysis paths, explicitly integrating provenance into the
visual analysis process.

\textit{Take-away.}
Provenance is not merely metadata but an analytical resource. It can provide a
mechanism for understanding how an automatically assembled visualization
arrived at a particular result.

\textbf{Guideline 5: Design the Persistent Layer to Be Robust to Data Change}

Visualization infrastructure should be designed with the expectation that data
will evolve over time, including changes in schema, content, and analytical
focus. Rather than requiring every generated application to remain stable
indefinitely, the persistent infrastructure should allow application layers to
change without losing data semantics and provenance.

\textit{Example.}
Xu et al. \cite{Xu2020ProvenanceSurvey} provide a comprehensive survey on
visualization provenance and interaction analysis, highlighting how evolving
data, user interactions, and analytical intent challenge the stability of
visualization systems. The survey synthesizes approaches that explicitly
manage change through provenance, versioning, and interaction histories.

\textit{Take-away.}
Robustness to data change is fundamentally a data management concern.
Separating persistent infrastructure from generated application logic may
reduce coupling between evolving data and user interfaces.

\textbf{Guideline 6: Make Governance Constraints Machine-Actionable}

Visualization design should respect data governance constraints, including
privacy, access control, consent, licensing, and responsible reuse. When
AI systems increasingly assemble visualization workflows, these constraints
must be represented in ways that can also be interpreted by machines.

\textit{Example.}
Dataspace-enabled analytics \cite{Fassbender2024Dataspace} likewise highlights the role of interoperable, governed data environments. The FAIRvis workshop \cite{FAIRvis2023Workshop,10964488} series explicitly
connects visualization research with FAIR data principles, emphasizing metadata
quality, interoperability, and responsible data sharing. Contributions discuss
how visualization workflows and artifacts themselves must comply with
governance and stewardship requirements.

\textit{Take-away.}
Visualization is not exempt from data governance obligations. If machines
increasingly assemble visualization workflows, governance information must
become part of the persistent, machine-accessible infrastructure.

\textbf{Guideline 7: Design Visualization Building Blocks for Machine Reuse}

Visualization techniques should increasingly be considered not only as
components for human software developers but also as potential building blocks
for AI-assisted development environments.

This requires clearly specified inputs and outputs, machine-readable metadata,
explicit assumptions, documented dependencies, stable APIs, examples, and
information about applicability and limitations. A visualization technique
whose implementation is technically available but whose requirements and
semantics are implicit may be difficult for both humans and AI agents to reuse
reliably.

\textit{Take-away.}
The practical value of visualization research software may increasingly depend
on whether both humans and AI agents can discover, understand, configure, and
compose its components correctly.

Across these examples and guidelines, a consistent pattern emerges:
AI-assisted software development does not make data management obsolete.
Instead, it shifts attention toward persistent artifacts that must remain
interpretable and reusable even when application-specific software becomes
increasingly dynamic.

\section{Discussion: Did LLMs Close the VisGap?}

The ability of LLMs to generate application code provides a compelling reason
to reconsider what constitutes sustainable visualization research software.

In one interpretation, LLMs could substantially reduce the traditional
software engineering gap between a published visualization technique and its
application in practice. If a domain scientist can describe an analytical
problem and an AI system can combine existing visualization libraries into an
appropriate application, researchers may no longer need to develop generic
interfaces covering every potential use case.

This possibility is particularly relevant because generic visualization
systems are expensive to develop and maintain. Supporting multiple datasets,
tasks, interaction paradigms, and user groups often results in increasingly
complex interfaces. AI-assisted generation could instead enable
use-case-specific interfaces to be constructed from reusable visualization
building blocks.

However, this does not imply that the VisGap disappears.

Instead, the gap may move from the \emph{application layer} toward the
\emph{infrastructure layer}. AI systems require reliable building blocks,
explicit data semantics, stable interfaces, documented assumptions, and
traceable transformations. Without these properties, generative AI merely
automates the construction of fragile visualization systems.

This leads to a different notion of sustainability. Traditionally, sustainable
visualization software often implies maintaining the complete application,
including its graphical user interface. In an AI-assisted ecosystem, it may be
more useful to distinguish between persistent and potentially disposable
artifacts.

Data, schemas, semantics, provenance, transformations, governance constraints,
and reusable visualization implementations should remain persistent.
Application-specific orchestration and graphical interfaces may, in suitable
contexts, become transient artifacts that are generated and adapted as needed.

This perspective also changes the role of open-source visualization software.
The objective may no longer be exclusively to provide complete open-source
applications. Instead, a particularly valuable research artifact could be a
well-documented, interoperable, machine-accessible implementation of a
visualization technique that can reliably become part of many generated
applications.

Prior work on open challenges in medical visualization demonstrates the importance of domain-specific interpretation, trustworthy interaction, and validation in high-stakes contexts \cite{Gillmann2021Challenges}. These requirements do not disappear when interface code is generated.

This argument does not imply that user interfaces or complete visualization
systems become irrelevant. Carefully designed interfaces remain essential in
many settings, particularly where interaction design itself constitutes the
research contribution or where systems operate in high-stakes environments.
Rather, AI-assisted development changes the trade-off between investing in a
generic application and investing in reusable infrastructure.

Consequently, an important future research question is not simply whether an
LLM can generate a visualization. Rather, we should ask:

\begin{quote}
\emph{What must visualization researchers provide so that humans and AI systems
can reliably transform visualization research into trustworthy applications?}
\end{quote}

Answering this question requires closer collaboration between visualization,
data management, software engineering, and AI research.

\section{Conclusions}

Large language models may substantially reduce the effort required to build
application-specific visualization software. They can generate interfaces,
connect libraries, transform data, and compose analytical workflows at a speed
that challenges established assumptions about how visualization research
software should be developed and maintained.

We argue, however, that this development does not remove the need for
sustainable visualization infrastructure. Instead, it may redefine what that
infrastructure is.

The persistent artifact of visualization research may increasingly cease to be
the complete graphical application. Data, schemas, semantics, provenance,
transformations, governance constraints, and reusable visualization components
can form a sustainable infrastructure from which application-specific
interfaces and workflows are generated on demand.

This shift makes established data management principles increasingly relevant
to visualization research. Generated software remains bounded by the quality
and semantics of its underlying data; generated transformations still require
provenance; generated workflows must remain reproducible; and generated
applications must respect governance constraints.

Thus, LLMs may reduce part of the traditional gap between visualization
research and visualization software, particularly the effort required to
construct use-case-specific application layers. They do not, however, eliminate
the underlying requirements for trustworthy and reusable research artifacts.

If anything, generative AI makes these requirements more explicit.

The challenge for visualization research is therefore no longer only to build
better applications, but to develop data and visualization building blocks that
can be reliably understood, reused, and composed---by humans as well as by
machines.

\newcommand{\etalchar}[1]{$^{#1}$}


\newpage

\end{document}